\documentclass[12pt]{article}
\usepackage[utf8]{inputenc}
\usepackage[T1]{fontenc}
\usepackage{lmodern}
\usepackage{amsmath,amssymb,amsthm}
\usepackage{xcolor}
\usepackage[authoryear,round]{natbib}
\usepackage[colorlinks=true,citecolor=blue,linkcolor=blue,urlcolor=blue]{hyperref}
\usepackage{cleveref}
\usepackage[margin=25mm]{geometry}
\usepackage{setspace}
\newtheorem{theorem}{Theorem}
\newtheorem{proposition}{Proposition}
\newtheorem{lemma}{Lemma}
\newtheorem{corollary}{Corollary}
\theoremstyle{definition}

\crefname{theorem}{Theorem}{Theorems}
\crefname{proposition}{Proposition}{Propositions}
\crefname{lemma}{Lemma}{Lemmas}
\crefname{corollary}{Corollary}{Corollaries}
\crefname{example}{Example}{Examples}

\title{The Limit Undersells\thanks{The author has been a regular summer visiting professor at IMPA (Instituto de Matem\'atica Pura e Aplicada) since 2000, and gratefully acknowledges its inspiring and creative environment.}}
\author{Jaime Orrillo\thanks{Catholic University of Brasília. E-mail: orrillo@p.ucb.br, jjoc@impa.br.}}
\date{December 2026}

\begin{document}
\maketitle

\begin{abstract}
Extreme value theory, used to model productivity, markups and social networks, is applied in the limit of many draws. We study finite economies in which agents receive a mixed Poisson number of draws. A policy that raises the mean of search intensities while shifting mass to both ends, so that their distribution functions cross once, makes the distributions of the maximum cross at most once, and exactly once in large enough economies, before and at infinity. With Pareto draws, the asymptotic approximation errs in a known direction: whenever it predicts that the policy raises average outcomes, the policy does so strictly in every finite economy, and the curvature threshold for a gain rises monotonically to its limit.
\end{abstract}



\newpage

\section{Introduction}

In many economic models an agent receives a number of draws from a distribution of values, such as ideas, productivities or utility shocks, and keeps the best one. Outcomes are then governed by the distribution of a maximum, and the analysis is carried out in the limit of many draws, where extreme value theory provides tractable distributions. \citet{Mangin2026} extends this theory to heterogeneous agents: the number of draws is mixed Poisson, so that agents differ in their expected number of draws, and heterogeneity changes the limiting distribution of the maximum and the effect of policies on average outcomes, with applications to aggregate productivity, markups and social networks.

The limit is an approximation. Applied work uses economies of finite size, such as networks with a moderate number of friends, and policies that change the mean and the dispersion of intensities at the same time. This paper asks in which direction the asymptotic prediction errs when such a policy is evaluated in a finite economy. We consider policies that raise the mean of intensities and shift mass to both ends, in the precise sense that the distribution functions of intensities before and after the policy cross once; this is a single-crossing condition, not an arbitrary increase in variance.

The answer is clean when the draws are Pareto, the leading case in applications. Write $\beta$ for the curvature of the outcome in the value of the maximum. The asymptotic analysis delivers a threshold $\beta^*_\infty$: the policy raises the average outcome in the limit when $\beta>\beta^*_\infty$. We show that in every finite economy the corresponding threshold $\beta^*(\theta)$, where $\theta$ is the mean number of draws, is strictly smaller: whenever the asymptotic analysis predicts a weak gain, the gain is strict in every finite economy (\Cref{thm:bias}). Moreover, $\beta^*(\theta)$ is zero in small economies and rises monotonically to $\beta^*_\infty$ as the economy grows. The asymptotic approximation is therefore conservative, and the finite threshold converges monotonically to the asymptotic one. In the social-network example of \citet{Mangin2026}, where a policy raises the number of friends and the dispersion of popularity, this holds for every policy for which her limit analysis gives an interior threshold. At her critical increase of $12.5\%$ for a linear outcome, the leading terms before and after the policy cancel exactly, which explains why that value is critical in the limit, while the policy strictly raises the linear outcome in every finite network.

The results rest on one observation: the distribution of the maximum is a Laplace transform of the distribution of intensities. If the distribution functions of intensities cross once and the means differ, the Laplace transforms of the intensity distributions cross exactly once on the positive half-line, so that the distributions of the maximum cross at most once, and they do cross, transversally, inside the support of the draws once the mean number of draws is large enough (\Cref{prop:cross}). The crossing survives in the limit: after the usual normalization it converges to the unique crossing of the limit distributions (\Cref{cor:infinity}), and with Pareto draws the two crossings coincide exactly. Expected outcomes then compare through a threshold in the curvature of the outcome function (\Cref{prop:threshold}). For Pareto draws, the difference of average outcomes has an exact integral representation whose integrand is the difference of Laplace transforms, truncated at the mean number of draws; the single crossing of \Cref{prop:cross} then fixes the sign of the bias and the direction in which the threshold moves. \Cref{prop:cross}, \Cref{cor:infinity} and \Cref{prop:threshold} are taken from the companion paper \citet{OrrilloOneCrossing}, which also studies several crossings; we reproduce their short proofs to keep the paper self-contained. The new results are \Cref{thm:bias} and its application to the social-network example.

\paragraph{Related literature.} The tools are classical: variation diminishing and total positivity \citep{Karlin1968}, and single-crossing arguments for monotone comparative statics \citep{KarlinRubin1956,Athey2002}. The closest classical result is the cut criterion of \citet{KarlinNovikoff1963}: if the distribution function of $\Lambda_2$ crosses that of $\Lambda_1$ once from above, then $\mathbb E[f(\Lambda_2)]\ge\mathbb E[f(\Lambda_1)]$ for every convex $f$ when the means are equal, and for every increasing convex $f$ when $\Lambda_2$ has the higher mean. Since $\lambda\mapsto e^{-s\lambda}$ is convex, the first case gives $\mathcal L_{\Phi_2}\ge\mathcal L_{\Phi_1}$, which is part (a) of \Cref{prop:cross}. In the second case $e^{-s\lambda}$ is decreasing, so the criterion says nothing about Laplace transforms; and indeed they are not ordered, since they cross. Part (b) of \Cref{prop:cross}, on which the rest of the paper rests, does not follow from the cut criterion. Stochastic comparisons of random maxima, in which the number of terms is random and independent of the draws, are studied by \citet{ShakedWong1997} through orders based on ratios of Laplace transforms; such results deliver orders, whereas the comparisons here involve a crossing. \citet{Grandell1997} is a general reference on mixed Poisson distributions. From \citet{OrrilloStrictly} we take the ratio form of the single-crossing argument used in the proof of \Cref{prop:threshold} and the notion of a transversal crossing.

\section{Setting}

Let $G$ be a continuous distribution function with support in $[\underline x,\bar x]$, $-\infty<\underline x<\bar x\le\infty$, and $S=1-G$. An agent receives $N$ independent draws from $G$, where, conditional on an intensity $\Lambda\ge0$, $N$ is Poisson with mean $\Lambda$, and $\Lambda$ has distribution function $\Phi$ with finite mean. With $\Lambda=\theta\tau$ and $\tau$ of mean one this is the mixed Poisson search technology of \citet{Mangin2026}. Let $M$ be the maximum of the draws, with $M=\underline x$ if $N=0$, and write $\mathcal L_\Phi(s)=\int_{[0,\infty)}e^{-s\lambda}\,d\Phi(\lambda)$ for the Laplace transform of $\Phi$.

\begin{lemma}\label{lem:max}
For $x\ge\underline x$, $\Pr(M\le x)=\mathcal L_\Phi\big(S(x)\big)$.
\end{lemma}

\begin{proof}
Conditional on $\Lambda=\lambda$, $\Pr(M\le x)=\sum_{n\ge0}e^{-\lambda}\frac{\lambda^n}{n!}G(x)^n=e^{-\lambda S(x)}$; integrate over $\Phi$.
\end{proof}

This is Lemma 3 of \citet{Mangin2026} written in terms of intensities. The maximum has an atom at $\underline x$, of mass $\Pr(M=\underline x)=\mathcal L_\Phi(1)$, the probability of no draws; this is why the lower endpoint is taken finite. For two intensity distributions $\Phi_1,\Phi_2$ with means $m_1,m_2$, let $H_i$ be the distribution function of the maximum, $\Delta=\Phi_1-\Phi_2$, and
\[
D(s)=\mathcal L_{\Phi_1}(s)-\mathcal L_{\Phi_2}(s),\qquad\text{so that}\qquad H_1(x)-H_2(x)=D\big(S(x)\big).
\]
Integration by parts gives $\mathcal L_\Phi(s)=s\int_0^\infty e^{-s\lambda}\Phi(\lambda)\,d\lambda$ for $s>0$, hence
\begin{equation}\label{eq:D}
D(s)=s\,\psi(s),\qquad \psi(s)=\int_0^\infty e^{-s\lambda}\Delta(\lambda)\,d\lambda .
\end{equation}
Since $\Delta=(1-\Phi_2)-(1-\Phi_1)$ is integrable, $\int_0^\infty\Delta(\lambda)\,d\lambda=m_2-m_1$.

\section{Crossing of the distributions of the maximum}

Say that $\Phi_2$ \emph{crosses $\Phi_1$ once from above} if there is $\lambda^*\ge0$ with $\Delta\le0$ on $[0,\lambda^*)$ and $\Delta\ge0$ on $(\lambda^*,\infty)$, and $\Delta\ne0$ on a set of positive measure: $\Phi_2$ puts more mass on low intensities and on high intensities. This is a single-crossing condition on distribution functions, not a dispersion order: an arbitrary increase in variance or in heterogeneity need not satisfy it, and nothing below applies to such changes.

\begin{proposition}\label{prop:cross}
Let $\Phi_2$ cross $\Phi_1$ once from above. The function $s\mapsto e^{s\lambda^*}\psi(s)$ is strictly decreasing on $(0,\infty)$. Consequently:
\begin{enumerate}
\item[(a)] if $m_2=m_1$, then $H_2(x)>H_1(x)$ whenever $0<S(x)\le1$: the maximum is first-order stochastically smaller under $\Phi_2$;
\item[(b)] if $m_2>m_1$ and $\Delta<0$ on a subset of $[0,\lambda^*)$ of positive measure, there is $s^*\in(0,\infty)$ such that $H_1(x)>H_2(x)$ when $S(x)<s^*$ and $H_1(x)<H_2(x)$ when $s^*<S(x)\le1$: the distributions of the maximum cross at most once, $\Phi_2$ giving more mass to high maxima and to low maxima. The crossing lies in the support of $G$ if and only if $s^*<1$; if $s^*\ge1$, then $H_1\ge H_2$ on the whole support and the maximum under $\Phi_2$ dominates to first order.
\end{enumerate}
\end{proposition}

\begin{proof}
Differentiating under the integral, which is justified by integrability of $\lambda e^{-s(\lambda-\lambda^*)}\Delta(\lambda)$ for $s>0$,
\[
\frac{d}{ds}\Big(e^{s\lambda^*}\psi(s)\Big)=-\int_0^\infty(\lambda-\lambda^*)\,e^{-s(\lambda-\lambda^*)}\,\Delta(\lambda)\,d\lambda<0,
\]
because $(\lambda-\lambda^*)\Delta(\lambda)\ge0$ for every $\lambda$, with strict inequality on a set of positive measure. By dominated convergence, $e^{s\lambda^*}\psi(s)\to m_2-m_1$ as $s\downarrow0$. In case (a) the limit is $0$, so $\psi<0$ on $(0,\infty)$, and $H_1-H_2=D\circ S<0$ by \eqref{eq:D}. In case (b) the limit is positive, while, as $s\to\infty$, the contribution of $(\lambda^*,\infty)$ stays below $\int_{\lambda^*}^\infty\Delta(\lambda)\,d\lambda$ and that of $[0,\lambda^*)$ tends to $-\infty$ by monotone convergence. The strictly decreasing function has exactly one zero $s^*$, and the sign pattern of $D(S(x))$ follows from $D=s\psi$.
\end{proof}

In case (b) the crossing is not only unique but transversal, in the sense of \citet{OrrilloStrictly}: the difference has a nonzero derivative at its zero. Indeed, with $\chi(s)=e^{s\lambda^*}\psi(s)$, the proof shows $\chi(s^*)=0$ and $\chi'(s^*)<0$, so that, by \eqref{eq:D},
\[
D'(s^*)=\psi(s^*)+s^*\psi'(s^*)=s^*e^{-s^*\lambda^*}\big(\chi'(s^*)-\lambda^*\chi(s^*)\big)=s^*e^{-s^*\lambda^*}\chi'(s^*)<0 .
\]
Consequently, if $s^*<1$ and $G$ has a density $g$ with $g(x^*)>0$ at the point where $S(x^*)=s^*$, then $\frac{d}{dx}(H_1-H_2)(x^*)=-D'(s^*)\,g(x^*)>0$: the distributions of the maximum cross transversally, with no tangency.

Case (a) is the comparison of a Poisson technology with a mixed Poisson one in Corollary 1 of \citet{Mangin2026}, extended to any two intensity distributions with equal means whose distribution functions cross once, and to every finite mean number of draws. When $\Delta\ge0$ everywhere, $\Phi_2$ dominates $\Phi_1$ to first order and $H_1>H_2$; the proposition covers the remaining case, in which a higher mean comes with more mass at both ends. Three statements should be kept apart: the zero $s^*$ of $D$ on $(0,\infty)$ always exists in case (b); it gives a crossing of $H_1$ and $H_2$ in the support of $G$ only if $s^*<1$; and whether that crossing changes the comparison of expected outcomes depends on the outcome function (\Cref{prop:threshold}). Scaling both intensity distributions by $c>0$ replaces $\mathcal L_{\Phi_i}(s)$ by $\mathcal L_{\Phi_i}(cs)$ and hence $s^*$ by $s^*/c$, so the crossing lies inside the support once the mean number of draws is large enough.

\subsection{The crossing at infinity}\label{sec:infinity}

Let the intensities scale with the mean number of draws: $\Lambda_i=\theta\tau_i$, where $\tau_1,\tau_2$ have distribution functions $\Psi_1,\Psi_2$ satisfying the hypotheses of \Cref{prop:cross}(b), which are invariant under scaling. Let $D_1=\mathcal L_{\Psi_1}-\mathcal L_{\Psi_2}$ and let $s_1^*$ be its unique zero in $(0,\infty)$. Since $\mathcal L_{\Phi_i}(s)=\mathcal L_{\Psi_i}(\theta s)$, the difference for mean scale $\theta$ is $D_1(\theta s)$, with unique zero $s_1^*/\theta$. Hence the crossing lies in the support of $G$ if and only if $\theta>s_1^*$, and, in the original variable, it moves to the upper end of the support as $\theta\to\infty$. Its position stabilizes after normalization. Suppose that there are $a_\theta>0$ and $b_\theta$ such that
\begin{equation}\label{eq:H}
\theta\,S(a_\theta z+b_\theta)\ \longrightarrow\ u(z)\qquad(\theta\to\infty)\quad\text{for every }z\in I,
\end{equation}
where $I$ is an open interval and $u:I\to(0,\infty)$ is continuous, strictly decreasing and onto. This is the usual normalization in extreme value theory: $u(z)=z^{-1/\gamma}$ on $(0,\infty)$ in the Fr\'echet case, $u(z)=e^{-z}$ on $\mathbb R$ in the Gumbel case, and $u(z)=(-z)^{1/\gamma}$ on $(-\infty,0)$ in the Weibull case. For the Pareto distribution $S(x)=(x/x_0)^{-1/\gamma}$ of \Cref{sec:network}, \eqref{eq:H} holds with $a_\theta=x_0\theta^{\gamma}$, $b_\theta=0$ and $u(z)=z^{-1/\gamma}$, with equality once $z\ge\theta^{-\gamma}$.

\begin{corollary}\label{cor:infinity}
Under \eqref{eq:H}, for every $z\in I$,
\[
\Pr\Big(\frac{M-b_\theta}{a_\theta}\le z\Big)\ \longrightarrow\ H_i^\infty(z)=\mathcal L_{\Psi_i}\big(u(z)\big),\qquad i=1,2,
\]
and $H_1^\infty-H_2^\infty=D_1\circ u$ has exactly one zero in $I$, at $z^*=u^{-1}(s_1^*)$, with $H_1^\infty<H_2^\infty$ below $z^*$ and $H_1^\infty>H_2^\infty$ above it. Moreover, every normalized crossing point $z^*_\theta$, that is every $z$ with $\theta S(a_\theta z+b_\theta)=s_1^*$, converges to $z^*$. With the normalizations in which $u(z)=z^{-1/\gamma}$ on $(0,\infty)$, $u(z)=e^{-z}$ on $\mathbb R$ and $u(z)=(-z)^{1/\gamma}$ on $(-\infty,0)$, respectively, $z^*=(s_1^*)^{-\gamma}$ in the Fr\'echet case, $z^*=-\log s_1^*$ in the Gumbel case and $z^*=-(s_1^*)^{\gamma}$ in the Weibull case. In each case $u$ is differentiable with $u'<0$, so the limit crossing is transversal: $(D_1\circ u)'(z^*)=D_1'(s_1^*)\,u'(z^*)>0$.
\end{corollary}

\begin{proof}
By \Cref{lem:max}, $\Pr(M\le a_\theta z+b_\theta)=\mathcal L_{\Psi_i}\big(\theta S(a_\theta z+b_\theta)\big)$, which converges to $\mathcal L_{\Psi_i}(u(z))$ by \eqref{eq:H} and continuity of $\mathcal L_{\Psi_i}$ on $(0,\infty)$. Since $u$ is a strictly decreasing bijection of $I$ onto $(0,\infty)$ and $D_1$ is positive on $(0,s_1^*)$ and negative on $(s_1^*,\infty)$ by \Cref{prop:cross}(b), $D_1\circ u$ is negative for $z<z^*$ and positive for $z>z^*$. For the last statement, let $\varepsilon>0$ with $[z^*-\varepsilon,z^*+\varepsilon]\subset I$. Then $u(z^*-\varepsilon)>s_1^*>u(z^*+\varepsilon)$, so by \eqref{eq:H} there is $\theta_\varepsilon$ such that $\theta S(a_\theta(z^*-\varepsilon)+b_\theta)>s_1^*>\theta S(a_\theta(z^*+\varepsilon)+b_\theta)$ for $\theta\ge\theta_\varepsilon$. Since $z\mapsto\theta S(a_\theta z+b_\theta)$ is nonincreasing, every $z$ with $\theta S(a_\theta z+b_\theta)=s_1^*$ lies in $(z^*-\varepsilon,z^*+\varepsilon)$.
\end{proof}

The limits $H_i^\infty$ are the extreme value distributions with heterogeneous agents of \citet{Mangin2026}. The corollary says that the single crossing of \Cref{prop:cross} is not an artefact of finite means: as the economy grows the crossing changes scale but persists, and its normalized position depends only on the normalized intensity distributions, through $s_1^*$, and on the domain of attraction, through $u$.

For the Pareto distribution the limit is attained exactly. Since $\theta S(a_\theta z)=z^{-1/\gamma}$ for every $z\ge\theta^{-\gamma}$, \Cref{lem:max} gives
\[
\Pr\Big(\frac{M}{a_\theta}\le z\Big)=\mathcal L_{\Psi_i}\big(z^{-1/\gamma}\big)=H_i^\infty(z)\qquad\text{for every }z\ge\theta^{-\gamma}\text{ and every }\theta>0,
\]
so that, above the lower end of the support, the normalized maximum has exactly the limit distribution. In particular, for every $\theta>s_1^*$ the point $z^*=(s_1^*)^{-\gamma}$ satisfies $z^*>\theta^{-\gamma}$, and the normalized crossing is $z^*_\theta=z^*$: the crossing before infinity and the crossing at infinity are the same point, for every mean number of draws for which the crossing lies in the support.

\section{Expected outcomes and a threshold in curvature}

Let $\zeta$ be nondecreasing and absolutely continuous on $[\underline x,\bar x)$ with $\int\zeta'(x)\big(1-H_i(x)\big)\,dx<\infty$ for $i=1,2$. Then $\mathbb E_i[\zeta(M)]=\zeta(\underline x)+\int\zeta'(x)\big(1-H_i(x)\big)\,dx$, so
\begin{equation}\label{eq:gap}
\mathbb E_2[\zeta(M)]-\mathbb E_1[\zeta(M)]=\int\zeta'(x)\,d(x)\,dx,\qquad d(x)=H_1(x)-H_2(x).
\end{equation}
Under \Cref{prop:cross}(b) with $s^*<1$, $d$ is single crossing with an interior crossing point: $d\le0$ below $x^*$ and $d\ge0$ above it, where $x^*$ is the point of the support with $S(x^*)=s^*$, which exists because $S$ is continuous and nonincreasing with $S(\underline x)=1$. If $s^*\ge1$, $d\ge0$ on the support.

\begin{proposition}\label{prop:threshold}
Let $(\zeta_\beta)_{\beta\in B}$, $B\subseteq\mathbb R$ an interval, be outcome functions as above with $\zeta_\beta'(x)=k(x,\beta)>0$, and suppose that $k(x,\beta_2)/k(x,\beta_1)$ is strictly increasing in $x$ whenever $\beta_1<\beta_2$. Under the hypotheses of \Cref{prop:cross}(b), with $d$ nonzero on a set of positive measure, the gap $\delta(\beta)=\mathbb E_2[\zeta_\beta(M)]-\mathbb E_1[\zeta_\beta(M)]$ satisfies: if $\beta_1<\beta_2$ and $\delta(\beta_1)\ge0$, then $\delta(\beta_2)>0$. Hence the set $A=\{\beta\in B:\delta(\beta)\ge0\}$ is an upper set of $B$, $\delta>0$ on $A$ except possibly at its least element, and with $\beta^*=\inf A$ (and $\beta^*=\sup B$ if $A=\emptyset$) we have $\delta<0$ for $\beta<\beta^*$ and $\delta>0$ for $\beta>\beta^*$. If $A=\emptyset$ the less dispersed environment is better for every $\beta\in B$; if $A=B$ the more dispersed one is better for every $\beta\in B$, except possibly at $\inf B$ when it belongs to $B$; the threshold is interior exactly when $\emptyset\ne A\ne B$. If $s^*\ge1$, then $A=B$ and $\delta>0$ on $B$.
\end{proposition}

\begin{proof}
If $s^*\ge1$, then $d\ge0$ and $d\ne0$ on a set of positive measure, so $\delta(\beta)=\int k(x,\beta)d(x)\,dx>0$ for every $\beta$. Let $s^*<1$ and write $R(x)=k(x,\beta_2)/k(x,\beta_1)$. By \eqref{eq:gap},
\[
\delta(\beta_2)=\int k(x,\beta_1)\,d(x)\big(R(x)-R(x^*)\big)\,dx+R(x^*)\,\delta(\beta_1).
\]
The integrand is nonnegative, because $d$ and $R-R(x^*)$ have the same sign, and positive where $d\ne0$ and $x\ne x^*$, a set of positive measure. Since $R(x^*)>0$ and $\delta(\beta_1)\ge0$, $\delta(\beta_2)>0$.
\end{proof}

The argument is the classical one for single-crossing integrands, as in \citet{KarlinRubin1956} and \citet{Athey2002}, in the ratio form of strict log-supermodularity used in \citet{OrrilloStrictly}, here with the parameter of the outcome function in place of the parameter of the kernel. The threshold may be an endpoint of $B$, in which case one of the two regimes is empty. For power outcomes $\zeta_\beta(x)=b\,x^\beta$ on $x>0$, $k(x,\beta_2)/k(x,\beta_1)=(\beta_2/\beta_1)x^{\beta_2-\beta_1}$ is strictly increasing. Hence the set of curvatures $\beta$ for which the more dispersed environment with the higher mean yields higher expected outcomes is an upper interval of $B$, possibly empty or all of $B$; \Cref{sec:network} gives an example in which both regimes are present.

\section{The bias of the asymptotic prediction}\label{sec:bias}

In this section the draws are Pareto, $S(x)=(x/x_0)^{-1/\gamma}$ for $x\ge x_0>0$, with $\gamma\in(0,1)$, the outcomes are $\zeta_\beta(x)=b\,x^\beta$ with $b>0$ and $\beta\in B=(0,1/\gamma)$, so that average outcomes are finite, and the intensities are $\Lambda_i=\theta\tau_i$, where $\tau_1,\tau_2$ have distribution functions $\Psi_1,\Psi_2$ satisfying the hypotheses of \Cref{prop:cross}(b). As in \Cref{sec:infinity}, $D_1=\mathcal L_{\Psi_1}-\mathcal L_{\Psi_2}$, whose unique zero in $(0,\infty)$ we now denote $r_0$, so that $D_1>0$ on $(0,r_0)$ and $D_1<0$ on $(r_0,\infty)$. Write $q=\beta\gamma\in(0,1)$, $\delta_\theta(\beta)=\mathbb E_2[\zeta_\beta(M)]-\mathbb E_1[\zeta_\beta(M)]$ for mean scale $\theta$, $\beta^*(\theta)$ for the threshold of \Cref{prop:threshold}, and
\[
J_\theta(q)=\int_0^\theta r^{-q-1}D_1(r)\,dr\quad(0<\theta\le\infty),\qquad m(q)=\mathbb E[\tau_2^{\,q}]-\mathbb E[\tau_1^{\,q}] .
\]
The integrals converge, since $|D_1(r)|\le(m_1+m_2)\,r$ and $|D_1|\le1$.

\begin{theorem}\label{thm:bias}
\begin{enumerate}
\item[(a)] For every $\theta>0$ and $\beta\in B$, $\delta_\theta(\beta)=b\,q\,x_0^{\beta}\,\theta^{q}\,J_\theta(q)$.
\item[(b)] $J_\infty(q)=\Gamma(1-q)\,m(q)/q$, and $\delta_\theta(\beta)/\big(b\,x_0^\beta\theta^q\,\Gamma(1-q)\big)\to m(q)$ as $\theta\to\infty$.
\item[(c)] Either $m>0$ on $(0,1)$, and we set $\beta^*_\infty=0$; or there is a unique $q_\infty\in(0,1)$ with $m<0$ on $(0,q_\infty)$ and $m>0$ on $(q_\infty,1)$, and we set $\beta^*_\infty=q_\infty/\gamma$.
\item[(d)] If $m(\beta\gamma)\ge0$, then $\delta_\theta(\beta)>0$ for every $\theta>0$. Consequently, if $\beta^*_\infty>0$, then $\beta^*(\theta)<\beta^*_\infty$ for every $\theta>0$.
\item[(e)] $\beta^*(\theta)=0$ for $\theta\le r_0$. On $(r_0,\infty)$, $\beta^*$ is nondecreasing, strictly increasing wherever it is positive, and $\beta^*(\theta)\to\beta^*_\infty$ as $\theta\to\infty$.
\end{enumerate}
\end{theorem}

\begin{proof}
(a) Conditional on $\Lambda=\lambda$, $\Pr(M>x)=1-e^{-\lambda S(x)}$ for $x\ge x_0$ by \Cref{lem:max}, so
\[
\mathbb E[M^\beta\mid\Lambda=\lambda]=x_0^\beta+\int_{x_0}^\infty\beta x^{\beta-1}\big(1-e^{-\lambda S(x)}\big)\,dx=x_0^\beta\Big(1+q\int_0^1t^{-q-1}\big(1-e^{-\lambda t}\big)\,dt\Big),
\]
with the substitution $t=S(x)$, that is $x=x_0t^{-\gamma}$. Averaging over $\Lambda_i=\theta\tau_i$ and subtracting,
\[
\delta_\theta(\beta)=b\,x_0^\beta\,q\int_0^1t^{-q-1}D_1(\theta t)\,dt=b\,q\,x_0^\beta\,\theta^q\int_0^\theta r^{-q-1}D_1(r)\,dr .
\]
(b) For $x\ge0$, $\int_0^\infty r^{-q-1}(1-e^{-rx})\,dr=\Gamma(1-q)x^q/q$. Writing $D_1=(1-\mathcal L_{\Psi_2})-(1-\mathcal L_{\Psi_1})$ and applying Tonelli's theorem to each term gives the formula for $J_\infty$, and the limit follows from (a) since $J_\theta(q)\to J_\infty(q)$.

(c) Let $0<\theta\le\infty$ with $\theta>r_0$, let $q_1<q_2$ and put $R(r)=r^{-(q_2-q_1)}$, which is strictly decreasing. Since $D_1$ and $R-R(r_0)$ have the same sign, $D_1(R-R(r_0))\ge0$, with strict inequality on a set of positive measure, and
\[
J_\theta(q_2)=\int_0^\theta r^{-q_1-1}D_1(r)\big(R(r)-R(r_0)\big)\,dr+R(r_0)\,J_\theta(q_1)>R(r_0)\,J_\theta(q_1).
\]
Hence $J_\theta(q_1)\ge0$ implies $J_\theta(q_2)>0$. For $\theta=\infty$, $m$ has the sign of $J_\infty$ by (b), so $m(q_1)\ge0$ implies $m(q_2)>0$. Moreover $m$ is continuous on $(0,1]$ by dominated convergence, since $\tau^q\le1+\tau$, and $m(1)=m_2-m_1>0$; continuity at $q=0$ is not needed, and fails when an intensity has an atom at zero. By the property just proved, the set $\{q\in(0,1):m(q)<0\}$ is an initial segment of $(0,1)$. If it is empty, $m>0$ on $(0,1)$. Otherwise let $q_\infty$ be its supremum; continuity near $q=1$ gives $q_\infty<1$, continuity at $q_\infty$ gives $m(q_\infty)=0$, and $m<0$ on $(0,q_\infty)$, $m>0$ on $(q_\infty,1)$.

(d) If $m(q)\ge0$, then $J_\infty(q)\ge0$ by (b). If $\theta\le r_0$, then $J_\theta(q)>0$ because $D_1>0$ on $(0,\theta)$. If $\theta>r_0$, then $J_\theta(q)=J_\infty(q)-\int_\theta^\infty r^{-q-1}D_1(r)\,dr>J_\infty(q)\ge0$ because $D_1<0$ on $(\theta,\infty)$. In both cases $\delta_\theta(\beta)>0$ by (a). If $\beta^*_\infty>0$, then $m(q_\infty)=0$, so $\delta_\theta(\beta^*_\infty)>0$; since $\delta_\theta$ is continuous in $\beta$ by dominated convergence, $\delta_\theta(\beta^*_\infty-\varepsilon)>0$ for some $\varepsilon>0$, and \Cref{prop:threshold} gives $\beta^*(\theta)\le\beta^*_\infty-\varepsilon$.

(e) First, the threshold lies in $B$ whenever it is positive: since $m$ is continuous near $q=1$ and $m(1)>0$, there is $q<1$ with $m(q)>0$, so $\delta_\theta(q/\gamma)>0$ for every $\theta$ by (d); hence $A_\theta=\{\beta\in B:\delta_\theta(\beta)\ge0\}$ contains $q/\gamma<1/\gamma$, $\beta^*(\theta)\le q/\gamma$, and if $\beta^*(\theta)>0$ then $\beta^*(\theta)$ is an interior point of $B$ at which, by continuity of $\delta_\theta$, $\delta_\theta(\beta^*(\theta))=0$. If $\theta\le r_0$, then $J_\theta>0$ on $(0,1)$, so $\delta_\theta>0$ on $B$ and $\beta^*(\theta)=0$. Let $r_0<\theta<\theta'$. Then $J_{\theta'}(q)-J_\theta(q)=\int_\theta^{\theta'}r^{-q-1}D_1(r)\,dr<0$ for every $q$, so the set $A_\theta=\{\beta\in B:\delta_\theta(\beta)\ge0\}$ satisfies $A_{\theta'}\subseteq A_\theta$, and $\beta^*(\theta')\ge\beta^*(\theta)$. If $\beta^*(\theta)>0$, then $\delta_\theta(\beta^*(\theta))=0$, as shown above, hence $\delta_{\theta'}(\beta^*(\theta))<0$; since $A_{\theta'}$ is closed in $B$ and an upper set, $\beta^*(\theta')>\beta^*(\theta)$. Finally, if $\beta^*_\infty=0$, then $J_\theta>J_\infty>0$ for $\theta>r_0$ by the argument in (d), so $\beta^*(\theta)=0$. If $\beta^*_\infty>0$ and $0<\varepsilon<\beta^*_\infty$, then $J_\infty<0$ at $q=\gamma(\beta^*_\infty-\varepsilon)$, and since $J_\theta\to J_\infty$, $\delta_\theta(\beta^*_\infty-\varepsilon)<0$ for $\theta$ large, so that $\beta^*_\infty-\varepsilon\le\beta^*(\theta)<\beta^*_\infty$.
\end{proof}

Parts (a) and (b) hold without any crossing condition and are also used in \citet{OrrilloOneCrossing}, there to show that bounds on the number of curvature thresholds are sharp. Part (b) recovers, for Pareto draws, the asymptotic comparison of \citet{Mangin2026}: in the limit the ratio of average outcomes is $\mathbb E[\tau_2^{\,q}]/\mathbb E[\tau_1^{\,q}]$, and $\beta^*_\infty$ is the curvature at which it equals one. Parts (d) and (e) are the finite-economy content. The asymptotic analysis is conservative: whenever it predicts a weak gain from the policy, every finite economy has a strict gain. In small economies, $\theta\le r_0$, the crossing of the distributions of the maximum lies outside the support, the policy dominates to first order and it raises average outcomes for every curvature. As the economy grows, the set of curvatures for which the policy is beneficial shrinks monotonically to its limit. The representation in (a) explains why: the finite economy sees the difference of Laplace transforms only up to $r=\theta$, and the part beyond $\theta$, which the limit adds, is negative by \Cref{prop:cross}(b).

The theorem uses that the draws are exactly Pareto, through the exact representation (a). For distributions in the Fr\'echet domain of attraction that are only asymptotically Pareto, (b) still describes the limit, but the finite-economy representation has correction terms, and the sign of the bias is not established here.

\section{The social-network example}\label{sec:network}

In the peer-effects application of \citet{Mangin2026}, study effort has distribution $G(x)=1-(x/x_0)^{-1/\gamma}$ with $x_0=1-\gamma$, the outcome is $b\,x^\beta$, and a student of popularity $\pi$ has a Poisson number of friends with mean $\pi\theta$. Before a policy, every student has intensity $\theta$; after it, intensities are $\theta(1+\alpha)\pi$, with $\pi$ Pareto on $[1-\kappa,\infty)$ with tail index $\kappa\in(0,1)$, that is, with shape parameter $1/\kappa$, and mean one (Mangin writes $\lambda$ for $\kappa$; her ``popularity heterogeneity''). Thus $\tau_1\equiv1$ and $\tau_2=(1+\alpha)\pi$. If $(1+\alpha)(1-\kappa)<1$, then $\Psi_2$ crosses $\Psi_1$ once from above at $\lambda^*=1$, with $\Delta<0$ on $\big((1+\alpha)(1-\kappa),1\big)$ and mean $1+\alpha>1$, so \Cref{prop:cross}(b) and \Cref{thm:bias} apply; if $(1+\alpha)(1-\kappa)\ge1$, $\Psi_2$ dominates $\Psi_1$ to first order and the policy raises every outcome. For a planner whose only criterion is the average outcome $\mathbb E[b\,M^\beta]$, the threshold $\beta^*(\theta,\alpha)$ is the decision rule: the policy raises that criterion exactly when the curvature of the outcome in effort exceeds it. This is a statement about that objective, not a normative recommendation independent of it.

Since $\mathbb E[\pi^q]=(1-\kappa)^q/(1-q\kappa)$ for $q<1/\kappa$,
\[
1+m(q)=\frac{\big((1+\alpha)(1-\kappa)\big)^{q}}{1-q\kappa},\qquad q=\beta\gamma ,
\]
which for $\beta=1$ is the ratio of average outcomes after and before the policy that \citet{Mangin2026} displays in her Section~8.3. The function $\log(1+m)$ is strictly convex in $q$, vanishes at $q=0$ and has derivative $\log\big((1+\alpha)(1-\kappa)\big)+\kappa$ there.

\begin{proposition}\label{prop:network}
Let $\gamma,\kappa\in(0,1)$, $\alpha>0$ and $(1+\alpha)(1-\kappa)<1$. If $\log\big((1+\alpha)(1-\kappa)\big)+\kappa<0$, the asymptotic threshold $\beta^*_\infty(\alpha)\in(0,1/\gamma)$ is the unique root of $m(\beta\gamma)=0$, and for every $\theta>0$
\[
\beta^*(\theta,\alpha)<\beta^*_\infty(\alpha);
\]
moreover $\beta^*(\theta,\alpha)=0$ for $\theta\le r_0(\alpha)$, and $\beta^*(\cdot,\alpha)$ increases strictly to $\beta^*_\infty(\alpha)$ wherever it is positive. Otherwise the policy raises the average outcome for every $\beta\in(0,1/\gamma)$ and every $\theta>0$.
\end{proposition}

\begin{proof}
This is \Cref{thm:bias} with $\tau_1\equiv1$ and $\tau_2=(1+\alpha)\pi$; the condition on the derivative of $\log(1+m)$ at zero decides, by strict convexity, whether $m$ is negative near zero.
\end{proof}

With $\gamma=\kappa=1/2$, $q=\beta/2$ and $1+m(q)=(1+\alpha)^q2^{1-q}/(2-q)$, and an interior asymptotic threshold exists exactly when $\alpha<2/\sqrt e-1\approx0.213$. With $\alpha=1/8$, $(1+\alpha)(1-\kappa)=9/16$ and $\beta^*_\infty=1$: this is the critical increase of $12.5\%$ that \citet{Mangin2026} reports for a linear outcome. Its source is an exact cancellation. Here $x_0=1/2$ and, by \Cref{lem:max} and the substitution $x=x_0u$,
\[
\mathbb E[M\mid\Lambda=\lambda]=x_0\Gamma(\tfrac12)\sqrt{\lambda}+x_0\int_0^1e^{-\lambda/u^2}\,du .
\]
Before the policy $\Lambda=\theta$, so the leading term is $x_0\Gamma(\tfrac12)\sqrt\theta$. After it $\Lambda=\tfrac98\theta\pi$, where $\pi$ has density $\tfrac12p^{-3}$ on $[\tfrac12,\infty)$, mean $\tfrac12\int_{1/2}^\infty p^{-2}\,dp=1$, and
\[
\mathbb E[\sqrt\pi]=\tfrac12\int_{1/2}^\infty p^{-5/2}\,dp=\tfrac{2\sqrt2}{3},\qquad
\mathbb E\big[\sqrt\Lambda\big]=\sqrt{\tfrac98\theta}\cdot\tfrac{2\sqrt2}{3}=\sqrt\theta .
\]
The leading terms before and after the policy therefore coincide exactly, for every $\theta$, and the comparison is decided by the remaining term, which the limit discards.

\begin{proposition}\label{prop:finite}
Let $\gamma=\kappa=1/2$ and $\alpha=1/8$. For every $\theta>0$,
\[
0<\delta_\theta(1)\le\frac{8x_0}{9\theta}\,e^{-9\theta/16}.
\]
Consequently $\beta^*(\theta,1/8)<1$ for every $\theta>0$, $\beta^*(\theta,1/8)=0$ for $\theta\le r_0$, and $\beta^*(\theta,1/8)$ increases to $1$.
\end{proposition}

\begin{proof}
Take $b=1$. Positivity and the statements on $\beta^*$ follow from \Cref{prop:network}, since $m(1/2)=0$. By \Cref{thm:bias}(a) and (b), $J_\infty(1/2)=0$, so $J_\theta(1/2)=-\int_\theta^\infty r^{-3/2}D_1(r)\,dr$ and, with $r=\theta s$,
\[
\delta_\theta(1)=\frac{x_0}{2}\int_1^\infty s^{-3/2}\big(\mathcal L_{\Psi_2}(\theta s)-e^{-\theta s}\big)\,ds\le\frac{x_0}{2}\int_1^\infty e^{-9\theta s/16}\,ds=\frac{8x_0}{9\theta}\,e^{-9\theta/16},
\]
because $\pi\ge1/2$ gives $\mathcal L_{\Psi_2}(\theta s)\le e^{-9\theta s/16}$ and $s^{-3/2}\le1$ on $(1,\infty)$.
\end{proof}

The bound shows that the gain at the critical policy vanishes exponentially fast as the network grows, which is why the asymptotic analysis places the critical increase exactly at $12.5\%$. The point $r_0$ below which the policy dominates is the zero of $D_1(s)=e^{-s}-\mathcal L_{\Psi_2}(s)$, where, integrating by parts,
\[
\mathcal L_{\Psi_2}(s)=e^{-9s/16}\Big(1-\frac{9s}{16}\Big)+\frac{81s^2}{256}\,E_1\Big(\frac{9s}{16}\Big),
\]
with $E_1$ the exponential integral. Evaluating this closed form in multiple-precision arithmetic gives $D_1(0.2959)>0>D_1(0.2961)$, with both values of order $10^{-6}$ and far above the evaluation error, so $r_0\in(0.2959,0.2961)$; by \Cref{cor:infinity}, the limit crossing of the normalized distributions of the maximum lies at $z^*=r_0^{-1/2}\approx1.84$.

\section{Concluding remarks}

The distribution of the maximum under mixed Poisson search is a Laplace transform of the distribution of intensities. A higher mean combined with a single crossing of the intensity distributions from above produces a single, transversal crossing of the distributions of the maximum, for every finite mean number of draws, and the crossing survives in the limit after the usual normalization. With Pareto draws, the difference of average outcomes is the difference of Laplace transforms truncated at the mean number of draws, and this representation shows that the asymptotic approximation is conservative: whenever it predicts a gain from a policy that raises the mean of intensities and shifts mass to both ends, so that their distribution functions cross once, the gain is strict in every finite economy, and the curvature threshold for a gain rises monotonically to its limit. In the social-network example of \citet{Mangin2026} this holds for every policy with an interior asymptotic threshold, and at her critical increase of $12.5\%$ a linear outcome gains in every finite network, by an amount that is exponentially small in the mean number of friends.

Two questions remain open for future research: whether the sign of the bias extends to draws that are only asymptotically Pareto, in the Fr\'echet domain of attraction, and to the Gumbel and Weibull domains; and how the bias behaves in the other applications of \citet{Mangin2026}, aggregate productivity and markups, where the intensities and the outcome functions take different forms.

\end{document}